%% file: Main_FTaC.tex
\documentclass[pdflatex,sn-basic]{sn-jnl}

\usepackage{graphicx}%
\usepackage{multirow}%
\usepackage{amsmath,amssymb,amsfonts}%
\usepackage{amsthm}%
\usepackage{mathrsfs}%
\usepackage[title]{appendix}%
\usepackage{xcolor}%
\usepackage{textcomp}%
\usepackage{manyfoot}%
\usepackage{booktabs}%
\usepackage{algorithm}%
\usepackage{algorithmicx}%
\usepackage{algpseudocode}%
\usepackage{listings}%
\usepackage{tabularx} 
\usepackage{xcolor}
\usepackage{bm}
\usepackage{siunitx} \DeclareSIUnit\bar{bar}
\usepackage{caption}
\usepackage{subcaption}
\usepackage{soul} 
\usepackage[version=4]{mhchem}
\usepackage{booktabs}
\usepackage{array}
\usepackage{longtable}  
\usepackage[percent]{overpic}  
\usepackage{placeins} 
\usepackage{afterpage}
\usepackage{framed,multirow}
\usepackage{hyperref}
\usepackage[switch,pagewise]{lineno} 
\usepackage{comment}

\usepackage{times}

\definecolor{Green2}{rgb}{0,0.5,0}

\newcolumntype{Y}{>{\centering\arraybackslash}X}

\begin{document}

\title[Article Title]{Impact of Pressure and Turbulence Intensity on Flame Dynamics and NOx Generation in Strained Lean Premixed Hydrogen Flames}

\author[1]{\fnm{Mohamad} \sur{Fathi}}
\author[1]{\fnm{Stefan}\sur{Hickel}}
\author[1,2]{\fnm{Nguyen Anh Khoa} \sur{Doan}}
\author*[1]{\fnm{Ivan} \sur{Langella}}\email{i.langella@tudelft.nl}

\affil[1]{\orgdiv{Faculty of Aerospace Engineering}, \orgname{Delft University of Technology}, \orgaddress{Kluyverweg 1}, \city{Delft}, \postcode{2629 HS}, \country{Netherlands}}
\affil[2]{\orgdiv{Faculty of Engineering}, \orgname{Imperial}, \orgaddress{South Kensington}, \city{London}, \postcode{SW7 2AZ}, \country{UK}}

\abstract{
Direct Numerical Simulations (DNS) of turbulent lean premixed hydrogen-air flames in a three-dimensional counterflow configuration are performed to investigate the  effects of elevated pressure and turbulence intensity on flame structure and \ce{NOx} emissions under intense strain conditions. Simulations span two equivalence ratios of \SI{0.5} and \SI{0.7} at \SI{1} and \SI{5}{\bar}, with turbulent intensities up to \SI{40}{\percent}. 
Results demonstrate that turbulence-driven strain is significantly more effective than curvature in affecting the heat release rate. In terms of emissions,
while turbulence primarily enhances \ce{NOx} production through flame surface area increase, it simultaneously induces a mean tangential strain that acts equivalently to bulk strain in suppressing the NOx production rate per unit area. 
Moreover, the study demonstrates that elevated pressure drastically amplifies NOx yields by shifting post-flame temperatures to sustained superadiabatic levels and intensifying three-body recombination reactions.
Finally, an analysis on the NO stretch factor, conducted to quantify the competing influences of strain and chemistry, shows that this quantity remains above unity for the ultra-lean flame ($\phi = 0.5$) but below unity for the lean flame ($\phi = 0.7$), indicating a critical dependence of \ce{NOx} sensitivity on equivalence ratio under intense strain at both 1 bar and high pressure conditions.
}

\keywords{turbulent counterflows, lean premixed flames, hydrogen combustion, highly strained flames, NOx generation, DNS}

\maketitle

\input{FTaC_inputs/01_Intro}

\input{FTaC_inputs/02_method}

\input{FTaC_inputs/03_Case}

\input{FTaC_inputs/04_Results}

\input{FTaC_inputs/05_Conclusions}

\section*{Acknowledgements}
Simulations were conducted on the Dutch National Supercomputer Snellius. The authors appreciate the assistance from the SURF cooperative and the Dutch Research Council (NWO) under grant no. 2023.044.

\section*{Statements and Declarations}
\begin{itemize}
\item Funding:
MF and IL thank the ERC Starting Grant OTHERWISE (grant no. 101078821) for financial support. 
\item Conflict of interest/Competing interests:
The authors have no relevant financial or non-financial interests to disclose.
\end{itemize}

\input{references.tex}

\end{document}

%% file: FTaC_inputs/01_Intro.tex
\section{Introduction}

Hydrogen is known to be a promising alternative energy carrier for future power systems because of its high energy content and clean combustion characteristics. However, its high adiabatic flame temperature compared to that of conventional hydrocarbon fuels often leads to significant nitrogen oxide (NOx) formation in air-breathing combustion systems.

Lean premixed combustion is a traditional strategy to mitigate these emissions by lowering the adiabatic flame temperature, but introduces several practical challenges such as flame blow-off, flashback, and thermoacoustic instabilities~\citep{ducruix2003combustion,oconnor2015transverse}. These challenges can be further amplified in hydrogen flames due to the high diffusivity of hydrogen relative to heat, which promotes variations in the local equivalence ratio and also triggers thermodiffusive instabilities~\citep{sivashinsky1982stability,frouzakis2015numerical,LapennaTDC2024,Berger2022}.
As compared to conventional fuels, hydrogen can stabilize and sustain combustion at very high strain rates~\citep{chen2000stretch,vance2022quantifying,porcarelli2024}. High levels of positive strain are indicated in asymptotic analyzes to mitigate thermodiffusive instabilities~\citep{sivashinsky1982stability}. These features make strain-based approaches, such as multiple-swirl injection~\citep{magnes2024impact}, particularly effective in reducing NOx emissions for lean-premixed hydrogen-air combustors~\citep{marzouk2005combined,porcarelli2024suppression,porcarelli2024mitigation}.

NOx emissions are strongly affected by the interaction of turbulent flow and pressure conditions in combustion systems.
Turbulence influences premixed combustion through two primary mechanisms. Firstly, it perturbs the local reaction-diffusion equilibrium, resulting in alterations to the burning rate~\citep{driscoll2008turbulent}. Secondly, it induces wrinkling and stretching of the flame surface, thereby augmenting the total flame surface area~\citep{veynante2002turbulent}. The tangential flame strain rate quantitatively characterizes the impact of the flow dynamics on the evolution of the flame surface area. \cite{trivedi2022turbulence} examined how changes in turbulence intensity (TI) and integral length scale affect premixed turbulent flames, using a set of DNS datasets from simulations that varied one parameter at a time while keeping others constant. Their study provided evidence that in the probability density functions (PDFs) of tangential strain rates, the peak height is reduced and the width increases with higher TI across all integral length scales, aligning with prior DNS results on unstrained flames~\citep{nivarti2017direct} and experiments on spherically expanding flames~\citep{liu2021local}. More recently, \cite{chu2024effects} demonstrated that the tangential strain rate at the flame surface is not strongly influenced by dilatation due to heat release in turbulent flames, and solenoidal turbulence plays the key role in changes in the tangential strain rate. 
In addition to turbulence, pressure is another key parameter that can strongly influence the dynamics of the lean premixed hydrogen-air flame. \cite{breer2023numerical} demonstrated that nitrogen oxide formation mechanisms and locations vary significantly with pressure for premixed hydrogen/methane fuel blends, making atmospheric pressure studies less applicable for higher pressures. \cite{wen2023numerical,wen2024numerical} investigated ultra-lean premixed hydrogen flames. They highlighted a clear shift from NNH-controlled \ce{NO} formation at low pressure to \ce{N2O}-pathway dominance at elevated pressure. Their DNS results indicate that higher pressure also enhances global flame reactivity and burning velocity, while promoting smaller, positively curved flame cells. A recent experimental study by \cite{lee2025effects} also confirms the key role of pressure on the flame structure and \ce{NOx} emission in lean-premixed hydrogen flames. They showed that elevating the pressure from \SI{1}{\bar} to \SI{4}{\bar} leads to a 3.5-fold increase in the NOx generation rate. Despite several advances, the combined effects of pressure and strain -- and their coupling with turbulence -- on flame dynamics and NOx formation are still not sufficiently understood. Addressing these aspects is the central objective of this study, which examines the impact of turbulence intensity (TI) and pressure on strained turbulent lean hydrogen flames.

The counterflow configuration has been widely adopted to investigate the direct influence of strain on flame behavior. Recent direct numerical simulation (DNS) by \cite{fathi2025effects} have demonstrated that overall NOx emissions decrease with increasing bulk strain at constant turbulence levels, consistent with the laminar findings of \cite{porcarelli2024mitigation}. In turbulent scenarios, both in-flame and post-flame NOx reductions are more significant than the laminar counterpart with the same bulk strain, which was shown to be due in part to better mixing, which limits the persistence of superadiabatic regions. It remained unclear, however, whether the turbulence-driven flame-tangential strain suppresses NOx in a manner similar to bulk strain, which in counterflow configurations is typically defined by the velocity of opposing jets and their separation distance~\citep{fathi2025effects}. Understanding this effect of turbulence is essential, as the absolute strain experienced by the flame changes with the turbulence levels. Moreover, while in~\cite{porcarelli2024} it was shown that NOx is qualitatively suppressed by tangential strain also at high pressure in laminar flames, pressure can affect the coupling between differential diffusion, stretch and flame wrinkling in turbulent conditions, thus affecting in turns NOx emissions and potentially the NOx-suppression mechanism by strain. These aspects are still not understood and are the objective of the present study.

To this end, we perform DNS of the multicomponent compressible Navier–Stokes equations with differential diffusion, variable thermo-transport properties, and finite-rate chemistry using a detailed NOx reaction mechanism. Turbulent counterflow flames are considered, with hot combustion products entering from one side and turbulent cold reactants from the other. At a fixed bulk strain rate of \SI{2000}{\per\second}, simulations are conducted for two lean premixed hydrogen flames with equivalence ratios of 0.5 and 0.7 to compare flame behavior under negative and slightly positive Markstein lengths~\citep{AcquavivaPL2025}. These differences influence the flame consumption speed and NOx suppression~\citep{porcarelli2024suppression}. Simulations with turbulence intensities up to 40\% are performed at \SI{1}{\bar}. To examine pressure effects, additional simulations at \SI{5}{\bar} are conducted for 40\% turbulence intensity and both equivalence ratios.

The structure of this paper includes: Section \ref{sec:method} on the numerical and physical models; Section \ref{sec:setup} on the test case configurations; Section \ref{sec:results} on the results, analyzing flame structures and \ce{NOx} production; and Section \ref{sec:conclusion} on conclusions and future research implications.

%% file: FTaC_inputs/02_method.tex
\section{Direct numerical simulations} \label{sec:method}
\subsection{Governing equations}
The reacting compressible Navier-Stokes equations with detailed transport properties and
chemical kinetics are solved using the finite-volume DNS code INCA~\citep{diegelmann2017three,fathi2022large,laguarda2024reynolds,wu2024passive,fathi2025numerical}. The governing equations are:
\begin{equation}
\begin{aligned}
\partial_{t} \rho + \nabla \cdot \left( \rho \mathbf{u} \right)&=0,\\
\partial_{t} ( \rho Y_{i} )+ \nabla \cdot \left( \rho Y_{i} \mathbf{u} \right) &= \nabla \cdot \mathbf{j}_{i} + \dot {\omega}_{i}, \\
\partial_{t} ( \rho \mathbf{u} ) + \nabla \cdot \left(\rho \mathbf{u} \mathbf{u}+p \mathbf{I} \right) &= \nabla \cdot \boldsymbol{\tau}, \\
\partial_{t} ( \rho e_t ) + \nabla \cdot \left( \left( \rho e_t+p \right) \mathbf{u} \right) &= \nabla \cdot \left( \mathbf{u} \cdot \boldsymbol{\tau}-\mathbf{q} \right).
\end{aligned}
\end{equation}
Here, $\rho$ represents the mixture density, $\mathbf{u}$ is the velocity vector, $p$ is the thermodynamic pressure, $e_t = e + 1/2 {\lvert \mathbf{u} \rvert}^2$ indicates the total specific internal energy with $e$ as the absolute internal energy of the mixture, $\boldsymbol{\tau}$ signifies the viscous stress tensor, and $\mathbf{q}$ is the heat flux vector. $Y_{i}$ denotes the mass fraction of species $i$, $\mathbf{j}_{i}$ is its diffusive mass flux vector, and $\dot{\omega}_{i}$ is its net mass production rate. 
The viscous stress tensor is given by:
\begin{equation}
\boldsymbol{\tau} = \mu \left( \nabla \mathbf{u} 
+ ( \nabla \mathbf{u} ) ^ { \textrm{T} } \right) - 2/3 \mu \left( \nabla \cdot \mathbf{u} \right) \mathbf{I}  ,
\end{equation}
The superscript $\textrm{T}$ indicates the transpose. The molecular viscosity $\mu$ of the mixture is calculated based on local composition and the Herning and Zipperer mixing rule \citep{herning1936calculation}.
The total heat flux $\textbf{q}$ includes heat conduction and enthalpy transport by species diffusion:
\begin{equation}
\mathbf{q}= -\lambda \nabla T - \sum_{i=1}^{\textrm{N}} { h_{i} \mathbf{j}_{i} } ,
\end{equation}
where $T$ denotes the temperature of the mixture and $h_{i}$ is the partial enthalpy of species $i$, which is calculated here via NASA polynomials~\citep{burcat2005third}.
The mixing rule of \cite{mathur1967thermal} is used to calculate the thermal conductivity $\lambda$ of the mixture.
Mass diffusion $\mathbf{j}_{i}$ is represented by a mixture-average approach, with an additional term to maintain mass conservation:
\begin{equation} 
\mathbf{j}_{i}=\rho D_{i} \nabla Y_{i}-Y_{i} \sum_{j=1}^{\textrm{N}} \rho D_{j} \nabla Y_{j} .
\end{equation}
The effective binary diffusion coefficient for species $i$ within the bulk mixture, denoted as $D_i$, is modeled using $D_i = \lambda / (\rho c_p \ce{Le}_i)$, where $c_p$ is the specific heat capacity and $\ce{Le}_i$ is the Lewis number for species $i$, which is considered constant per species. Soret and Dufour effects are neglected, as they do not alter the qualitative bahaviour~\citep{yao2024isolating,AcquavivaPL2025} and would significantly increase model complexity, uncertainty, and computational cost.
%
%
%
Lastly, the governing equations are closed by the ideal-gas caloric equation of state,
\begin{equation} 
    e=\sum_{i=1}^{\textrm{N}} Y_{i} \left( h_{i}(T) - { \mathcal{R}T }/ M_i  \right)  ,
\end{equation}
which implicitly defines the temperature. The pressure is computed explicitly using the volumetric ideal-gas equation of state, 
\begin{equation} 
    p = {\rho \mathcal{R}T} \sum_{i=1}^{\textrm{N}} Y_{i} / M_i.
\end{equation}
The Lewis numbers and the formulae for individual species' dynamic viscosity and thermal conductivity are provided in \cite{fathi2025effects}.

The Navier-Stokes equations are discretized on a uniform Cartesian mesh in a hexahedral domain. A second-order Strang splitting scheme~\citep{strang1968construction} is employed to decouple the stiff chemical source terms from the transport equations, yielding a set of stiff ordinary differential equations (ODEs). These ODEs are solved using the ERENA method~\citep{morii2016erena}, which is based on a quasi-steady-state approximation and an explicit formulation for mass conservation. The ERENA error tolerance is set to \si{10^{-9}}, and the solution is renormalized to ensure exact mass conservation.
The governing equations for mass, momentum, and energy are spatially discretized using a finite-volume approach. Viscous fluxes are evaluated with second-order central differences, while inviscid fluxes are discretized using a high-order nonlinear reconstruction method following \cite{hickel2014}. The van Albada limiter is applied to the mass and internal-energy fluxes to ensure positivity of species mass fractions and consistency of mass and internal energy. This approach provides an oscillation-free pressure–velocity coupling through an approximate solution of the compressible Riemann problem, consistent with incompressible turbulence behavior in the low-Mach-number limit~\citep{hickel2014}. Time integration is performed using an explicit third-order Runge–Kutta scheme~\citep{gottlieb1998total}. The time step size is dynamically adjusted to maintain a maximum Courant–Friedrichs–Lewy number of unity.

\subsection{Reaction mechanism}
\ce{NOx} forms in hydrogen flames through three main pathways: the thermal Zeldovich mechanism, the \ce{N2O}-intermediate route, and the pathway involving diazenyl radicals (\ce{NNH}).
The thermal route is strongly temperature-dependent as a result of the high activation energy of its initiating reaction. In contrast, the \ce{N2O} intermediate pathway exhibits a weak temperature dependence, being driven mainly by a third-body reaction with low activation energy. The \ce{NNH} route is active primarily within the flame front and is governed by the concentrations of \ce{O} and \ce{H} radicals. These pathways are interconnected through shared intermediates and may influence one another.

Following \cite{fathi2025effects}, the chemical kinetics are modeled with Capurso et al.'s reduced kinetic scheme for \ce{NOx} formation~\citep{capurso2023nox} and the skeletal hydrogen mechanism of \cite{SANCHEZ20141}. The resulting mechanism consists of \SI{15} species and \SI{37} reactions. Most reaction rate coefficients are of Arrhenius form, except for some pressure-dependent ones in hydrogen combustion and nitrogen oxidation to account for collisional stabilization and fall-off effects that become important at elevated pressures. For the mechanism considered here, they are:
\begin{align}
 \ce{H} + \ce{O2}\; (+\ce{M}) & \Rightarrow \ce{HO2} \;(+ \ce{M}) \label{eq:H}\\
 \ce{H2O2} \;(+\ce{M}) &\Rightarrow \ce{2OH} \; (+\ce{M}) \\
 \ce{N2O} \;(+\ce{M}) &\Leftrightarrow \ce{N2} + \ce{O} \; (+\ce{M}).
\end{align}




\subsection{Characteristic boundary conditions}\label{sec:CBC}

With the turbulent counterflow configuration considered in the present work, intense turbulent eddies can frequently cross the computational boundaries, causing intermittent switching between inflow and outflow conditions. Under such circumstances, conventional inflow/outflow boundary conditions would lead to either strong spurious reflections or numerical instabilities. To overcome these issues, tailored characteristic-based non-reflecting boundary conditions (NSCBC) are employed.  In this formulation, a system of partial differential equations is solved within a layer of ghost cells surrounding the computational domain to track the propagation of acoustic, vorticity, and species–entropy waves:
\begin{equation}
\begin{aligned}
 \partial_{t} u_n &=- c (\tilde{L}^{+}-\tilde{L}^{-}) / 2 ,\\
 \partial_{t} u_{t_1} &=-c \tilde{L}^{t_1} ,\\
 \partial_{t} u_{t_2} &=-c \tilde{L}^{t_2} ,\\
 \partial_{t} p &=- \rho c(\tilde{L}^{+}+\tilde{L}^{-}) / 2 ,\\
\partial_{t} (\rho Y_k) &=\rho \tilde{L}^{s_k}-{\rho Y_k}(\tilde{L}^{+}+\tilde{L}^{-}) /2 ,
\end{aligned}
\end{equation}
where $c$ is the local speed of sound, and the subscripts $n$, $t_1$, and $t_2$ denote the normal and tangential directions at the boundary. The quantities $(\tilde{L}^{+},\tilde{L}^{-})$, $(\tilde{L}^{t_1},\tilde{L}^{t_2})$, and $\tilde{L}^{s_k}$ represent the acoustic, vorticity, and species–entropy wave strengths, respectively, each expressed as $\tilde{L}^{*} = \tilde{L}^{*}_{n} + \tilde{L}^{*}_{t}$ as suggested by \cite{petit2013large}.

At subsonic outlets, outgoing waves (entropy, vorticity, and one acoustic) naturally leave the domain, whereas the incoming acoustic mode is adjusted using a pressure-relaxation term. At subsonic inlets, all waves except one acoustic mode enter the domain and are corrected through relaxation relations involving velocity, temperature, and species composition. This approach minimizes wave reflections and ensures numerical stability in the presence of strong turbulent fluctuations. Further implementation details are available in the supplementary material of our prior work~\citep{fathi2025effects}.

%% file: FTaC_inputs/03_Case.tex
\section{Test cases and configurations} \label{sec:setup}
We conduct DNS of lean premixed hydrogen flames in a 3D turbulent counterflow setup for equivalence ratios of 0.5 and 0.7 (corresponding to negative and mildly positive Markstein lengths), turbulence intensities of 20\% and 40\%, and pressures \SI{1}{\bar} and \SI{5}{\bar}. The bulk strain rate is maintained constant at \SI{2000}{\per\second}. 

The computational domain is a rectangular box with dimensions of \numproduct{12x4x3}~\unit{\milli\meter} in the $x$, $y$, and $z$ directions. Simulations at 1 bar use a uniform mesh with grid spacing \SI{20}{\micro\meter}, while high-pressure simulations use a finer spacing of \SI{10}{\micro\meter}.  
Periodic boundary conditions are used for the $z$ direction. NSCBC outlet boundary conditions are used in the $y$ direction to set the operating pressure~\citep{yoo2005characteristic}. A cold turbulent stream of premixed reactants enters the boundary at $x = 0$ with a mean inflow velocity of \SI{10}{\meter\per\second}. Homogeneous isotropic turbulence with a given integral length scale and turbulence intensity is superimposed on the mean flow using the digital filter technique of \citep{laguarda2024analysis}. Turbulence injection is limited to a \numproduct{3x3}~\unit{\milli\meter} square area in the center of this boundary for numerical stability reasons. On the opposite face, at $x = 12~\unit{mm}$, a laminar stream of hot combustion products is introduced with an inflow velocity of \SI{14}{\meter\per\second}. The cold fresh gas stream has a temperature of \SI{1}{\kelvin} and the composition is set according to its equivalence ratio. Two equivalence ratios, \num{0.5} and \num{0.7}, are considered. Equilibrium temperature is assigned to the hot product stream while species composition in the same stream is assigned according to complete combustion, as detailed in Table~\ref{tab:composition}, and according to previous works~\citep{porcarelli2024,fathi2025}. 

\begin{table}[tb]
\centering
\fontsize{8pt}{9pt}\selectfont
\caption{Temperature and molar composition of the counterflow streams at different equivalence ratios.}
\label{tab:composition}
\begin{tabularx}{\linewidth}{|l||Y|Y||Y|Y|}
\hline
    & \multicolumn{2}{c||}{$\phi=0.5$} & \multicolumn{2}{c|}{$\phi=0.7$} \\ 
    & Reactants & Products & Reactants & Products \\ \hline
$T$ & 300~\unit{K} & 1640~\unit{K} & 300~\unit{K} & 2024~\unit{K} \\ \hline
\ce{H2} & 0.174 & 0.000 & 0.227 & 0.000 \\ \hline
\ce{O2} & 0.174 & 0.095 & 0.162 & 0.055 \\ \hline
\ce{N2} & 0.653 & 0.715 & 0.611 & 0.689 \\ \hline
\ce{H2O} & 0.000 & 0.190 & 0.000 & 0.256 \\ \hline
\end{tabularx}
\end{table}

The 3D DNS are initialized from fully developed quasi-2D solutions obtained using the same mesh resolution in the non-periodic directions. Statistical sampling begins at $t_s=\SI{6}{\milli\second}$, by which time the flow has reached a statistically stationary state. A conservative estimate of the flow-through time (FTT) is \SI{1.2}{\milli\second}, calculated from the maximum domain length of \SI{12}{\milli\meter} and the minimum injection velocity of \SI{10}{\meter\per\second}. Flow statistics are accumulated over five FTT for the low-pressure cases and over two FTT for the high-pressure cases.

\begin{figure}[tb]
\centering
\includegraphics[width=0.8\linewidth]{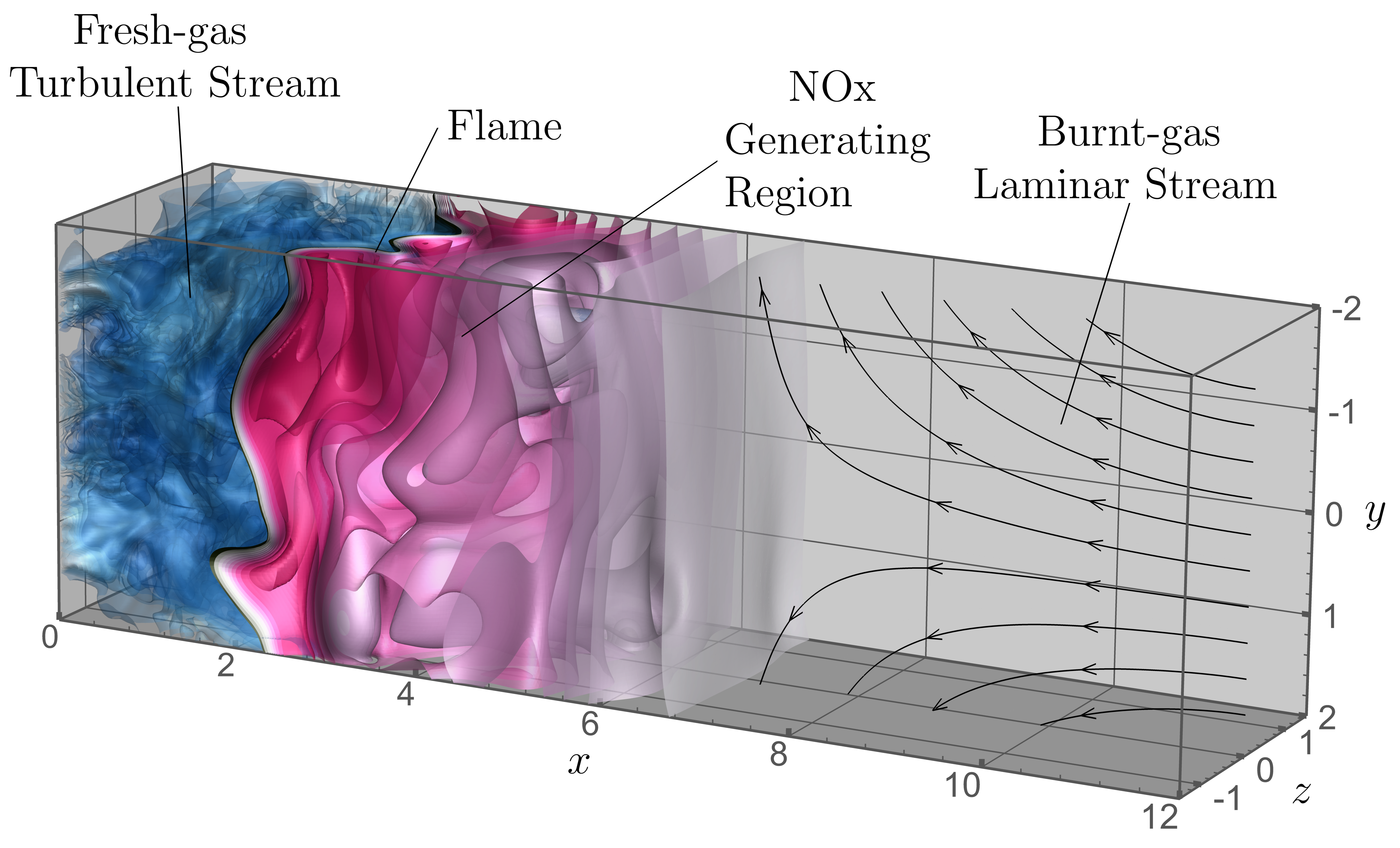}
\caption{An snapshot of turbulent counterflow premixed hydrogen-air flame. All dimensions are in \unit{mm}.} \label{fig:3d_rendering}
\vspace{-0.25cm}
\end{figure}

Figure~\ref{fig:3d_rendering} shows the structure of the \ce{NOx} formation within the turbulent counterflow configuration studied here. Turbulent reactants enter from the left at the specified turbulence intensity, while a laminar stream enters from the right to generate the bulk strain.  Black iso-lines mark the thin flame front.
%
Table~\ref{tab:case_params} summarises the test cases considered to study the effect of turbulence intensity (TI) and elevated pressure in highly strained lean premixed hydrogen-air flames. In this table, $\phi$ is the fresh-gas equivalence ratio, $u^\prime$ is the turbulence rms velocity, and $l_\text{t}$ is the integral length scale. While $u^\prime$ changes according to TI, $l_\text{t}$ is kept constant and equal to \SI{1}{mm}. The variable $\delta$ represents the thermal thickness of the laminar flame. 
For all test cases, the turbulent Reynolds number Re based on integral scales is less than 2800, and the turbulent Karlovitz number $\ce{Ka}_\text{T}$, as specified in Table \ref{tab:case_params}, is less than 100, indicating moderate turbulence~\citep{driscoll2020premixed}. In contrast, using the Kolmogorov length scale for the Karlovitz number ($\ce{Ka}_\text{K}$) results in a value greater than 100, placing both equivalence ratios in the high-Karlovitz-number category as suggested by \citep{berger2024effects}.
To compute the latter, the Kolmogorov length scale is estimated via $\eta_k = l_{\ce{t}}  \ce{Re}^{-3/4} $. 
\begin{table*}[!tb]
\centering
\fontsize{8pt}{9pt}\selectfont
\caption{Summary of the flame parameters and conditions. The kinematic viscosity of air at \num{300}\unit{\kelvin},
$\nu_{\rm air}=$ \num{1.6e-5} and \num{3.2e-5}~[\unit{\square \meter \per \second}] respectively at \SI{1} and \SI{5}{\bar},
is used as a reference. The flame thickness $\delta$ is estimated using the unity flame Reynolds number~\citep{Poinsot_Veynante_2012}. Superscript 0 refers to unstretched conditions.}\label{tab:case_params}
\begin{tabularx}{\linewidth}{|l||Y|Y|Y||Y|Y|Y|}
\hline 
& \multicolumn{3}{c||}{$\phi=0.5$} & \multicolumn{3}{c|}{$\phi=0.7$} \\ \hline
\;\;\;\;\;\;\;\;\;\;\;\;\;Test Case Label & Case A& Case B& Case E& Case C& Case D& Case F\\
(Turbulence Intensity, Pressure)&(0.2, \SI{1}{\bar})&(0.4, \SI{1}{\bar})&(0.4, \SI{5}{\bar})&(0.2, \SI{1}{\bar})& (0.4, \SI{1}{\bar})& (0.4, \SI{5}{\bar})\\ \hline

$s^\text{0}_\text{L}$ [\unit{m/s}]& 0.568& 0.568&0.245& 1.409& 1.409&  0.882\\ \hline

$\delta^\text{0}_\text{th}$ [\unit{\micro\meter}] & 400 &	400 &	116 &	334 &	334 & 59.8 \\  \hline
$\delta^\text{0}_\text{L} \equiv \nu_{\text{air}} / s^\text{0}_\text{L}  $ [\unit{\micro m}]& 28.3& 28.3&13.2& 11.4& 11.4&  3.65\\ \hline

$u^\prime / s^\text{0}_\text{L} $ & 3.52& 7.04& 16.35& 1.42& 2.84&  4.53\\ \hline
$l_\text{t} / \delta^\text{0}_\text{L} $  & 35.28& 35.28& 75.95& 87.48& 87.48& 273.87\\ \hline

 $\ce{Ka} = ( u^\prime/s^\text{0} _\text{L} )^{3/2} (l_\text{t}/\delta_\text{0})^{-1/2}$  & 1.11& 3.14&7.59& 0.18& 0.51&  0.58\\ \hline
$\ce{Da} = (l_\text{t}/\delta_\text{0}) (u^\prime/s^\text{0}_\text{L})^{-1}$ & 10.03& 5.01&4.65&  61.64& 30.82& 60.41\\ \hline
$\ce{Re}=\ce{Da}^2 \ce{Ka}^{2}=u^\prime l_\text{t}  / \nu_{\text{air}}$   & 124& 248&1241& 124& 248&  1241\\ 
\hline \hline
{$\ce{Ka}_\text{T} = (l_\text{t}/\delta^\text{0}_\text{th})^{-1/2} (u^\prime/s^\text{0}_\text{L})^{3/2}$}&  4.18 &	11.81	&22.56&	0.98	&2.76	&2.36
 \\  \hline
{$\ce{Ka}_\text{K} = ( \delta^0_\text{th} / \eta_k )^2 $} &221.5 &	626.7	&593.2&	154.1	&436.0	&156.5 \\ \hline
\end{tabularx}
\end{table*}

\begin{figure}[tb]
\centering
\includegraphics[width=0.6\linewidth]{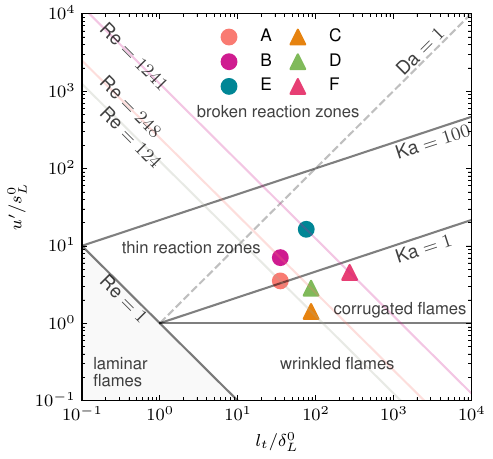}
\caption{Combustion regime diagram indicating the simulation conditions with labels as listed in Table~\ref{tab:case_params}.}\label{fig:borghi}
\vspace{-0.5cm}
\end{figure}

The combustion regimes of the flames considered in this study are identified using the Peters regime diagram shown in Fig.~\ref{fig:borghi}. The cases at $\phi=0.7$ fall within the corrugated flamelet regime, whereas those at $\phi=0.5$ are located in the thin reaction zone regime.
For the DNS at elevated pressure (cases E and F at \SI{5}{\bar}), the Karlovitz number is maintained at approximately the same level as in the corresponding atmospheric-pressure cases B and D (\SI{1}{\bar}, ${\rm TI}=0.4$). This leads to a substantial increase in the Reynolds number for the \SI{5}{\bar} flames.
On the contrary, the Reynolds number is kept the same when changing the equivalence ratio for the same turbulent intensity (cases A to C, B to D and E to F), since the integral length scale at the reactants inlet is also kept the same. This way the DNS dataset can be analysed either at constant Karlovitz number or at constant Reynolds number, allowing for different interpretation depending on the parameter studied. It is also worth to note that the Karlovitz number can increase either with  turbulent intensity (cases A to B and C to D) or with equivalence ratio (cases C to A, D to B and F to E), but the effects on the flame surface area and consequently emissions are qualitatively different as will be observed later, indicating that the Karlovitz number cannot alone be used to identify changes in flame characteristics.

%% file: FTaC_inputs/04_Results.tex
\section{Results and discussion}
\label{sec:results}
This section first explores the turbulent flame topology to assess the impact of increasing turbulence and pressure on flame structure in strained lean hydrogen-air cases, for the same bulk strain of \SI{2000}{\per\second}. Subsequently, flame structure and emissions are analysed in more detail
to quantify  turbulence and pressure effects and their interplay with the flame-tangential strain.

\subsection{Flame topology}

\begin{figure}[tb]
\centering
\includegraphics[width=0.45\linewidth]{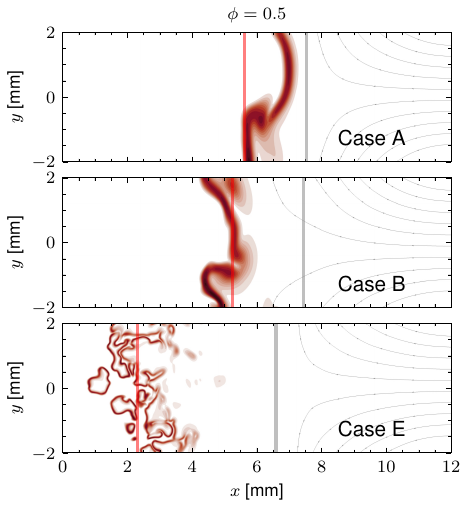}
\includegraphics[width=0.45\linewidth]{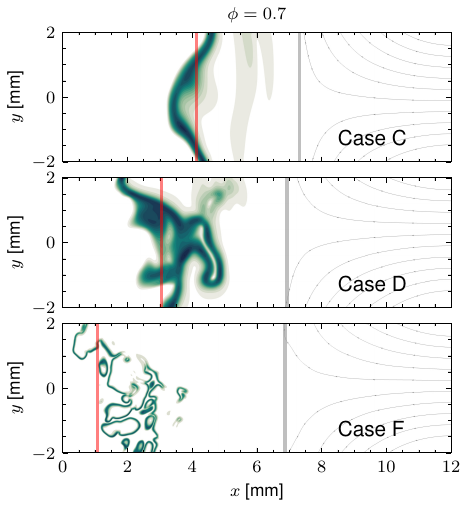}
\caption{Contours of flame surface density (FSD) plotted on the $z=0$ plane at an arbitrary instant of time. The red line shows the time-averaged location of the flame and the gray one shows the time-averaged location of the stagnation point as listed in Table.~\ref{tab:stags}} \label{fig:snaps_fsd}
\end{figure}

Figure~\ref{fig:snaps_fsd} illustrates the turbulent flame topology for the cases listed in Table~\ref{tab:case_params} using contours of flame surface density (FSD) on a representative $z$-plane. A turbulent stream of fresh gases flows  from the left, while a laminar stream of hot combustion products flows  from the right.
%
In turbulent flames, vortical perturbations interact with the flame front and contribute to the development of a wrinkled flame topology~\citep{pan2002role}.
For all cases in the present study, the rms velocity of the turbulent motion surpasses the flame propagation speed, causing substantial wrinkling, corrugation, and curvature of the flame front. 
Higher pressure reduces the laminar flame speed, making these effects more pronounced for cases E and F as compared respectively to cases B and D, despite the same TI. Furthermore, an increase in pressure results in a reduction of the flame thickness, which is markedly visible in Fig.~\ref{fig:snaps_fsd}. This thinner flame reaction zone under elevated pressure conditions amplifies the influence of the Darrieus-Landau instability on the local flame structure, thereby further augmenting the topological complexity of the local flame. The enhanced wrinkling for the high pressure cases in turns causes the flame to accelerate significantly for a similar Karlovitz number despite the lower flame speed (see Table~\ref{tab:stags}), which can be verified by looking at the vertical red lines in the figure, marking the flame average position. Here, we define the location of the flame as the point where the time-averaged hydrogen-based progress variable $c_{\ce{H2}}$ is half along the $y=z=0$ line. 

The flame position is further affected in lean premixed hydrogen flames by the effect of stretch (strain and curvature) on
the flame displacement speed~\citep{Law1989}, described as the flame's propagation speed relative to the background fluid. 
An increase in turbulence intensity (cases A to B, and C to D) for equivalence ratios of 0.5 and 0.7, respectively, is observed to shift the flame front to the left towards the reactants stream. This acceleration, is indeed mainly driven by an increased consumption speed, reported for the 6 cases  in Table~\ref{tab:sc}, which is in turn due to the increase in mean tangential strain rate driven by the increase in turbulence (to be shown later). 
The flame consumption speed was obtained from the integration of the heat release rate, as suggested by \cite{chen2008measurements} for non-unitary Lewis cases such as hydrogen combustion, through $s_c \equiv 1/[\rho^u (T^b-T^u)A_{yz}] \iiint \ce{HRR} / c_p \, dV$, where $A_{yz}$ is the cross-sectional area along the $x$ axis, $V$ is the volume of the simulation domain, and $c_p$ is the specific heat capacity of the mixture at constant pressure. 
%
%
\begin{table}[tb]
\centering
\fontsize{8pt}{9pt}\selectfont
\caption{Variation of the turbulent consumption speed in [\unit{m \per s}]. Values are reported as temporal mean $\pm$ standard deviation.} \label{tab:sc}
\begin{tabularx}{\linewidth}{|Y|Y||Y|Y|}
\hline
\multicolumn{2}{|c||}{$\phi=0.5$} & \multicolumn{2}{c|}{$\phi=0.7$} \\ \hline
Case A& $1.58 \pm 0.27$& Case C&$2.47 \pm 0.46$\\ \hline
Case B& $1.93\pm0.47$&Case  D&$3.36 \pm 0.64$\\ \hline
Case E& $4.66 \pm 0.59$ &Case  F& $5.43 \pm 0.74$\\  \hline
\end{tabularx}
\end{table}
%
Note that while the flame location is observed to change significantly, the stagnation point, where the axial time-averaged velocity is zero, remains largely unchanged by turbulent intensity or pressure. The area between the stagnation point and the location of the flame is of critical significance, as the formation of post-flame NOx can most possibly occur around this zone. As shown in Fig.~\ref{fig:snaps_fsd}, this active zone increases with an increase in the rms velocity of the fresh gas side or the operating pressure for the same counterflow axial distance.
Note that the effect of increasing flame speed with turbulent intensity cannot be instead related to the increase of Karlovitz number. In fact, the Karlovitz number increases also when decreasing the equivalence ratio (e.g. cases C to A, D to B and F to E), but in these cases the consumption speed decreases rather than increases as observed in Tab.~\ref{tab:sc}. This is because the mean tangential strain on the flame also decreases in theses cases, as will be shown later.

The average flame and stagnation plane positions for the various cases are summarised in Table~\ref{tab:stags}. 
Note that, although the turbulent flame is located nearer to the inlet in the higher pressure cases, which can restrict the physical development of turbulent eddies injected from the fresh gas side, there is always at least one integral length scale of distance which should be sufficient for turbulence development, even in the high pressure cases. 

%
%
%
\begin{table}[htb]
\centering
\fontsize{8pt}{9pt}\selectfont 
\caption{Time-averaged positions of the flame ($x_\text{fl}$) and stagnation plane ($x_\text{st}$) for different turbulence intensities and pressure. Positions are in \unit{\milli\meter}.}\label{tab:stags}
\begin{tabularx}{\linewidth}{|Y|Y|Y||Y|Y|Y|}
\hline
     \multicolumn{3}{|c||}{$\phi=0.5$} & \multicolumn{3}{c|}{$\phi=0.7$} \\ \hline
    Case& $x_\text{fl}$& $x_\text{st}$& Case& $x_\text{fl}$& $x_\text{st}$\\ \hline
A& 5.61& 7.53& C&4.13& 7.31\\ \hline
B& 5.26& 7.43& D&3.05& 6.93\\ \hline
E& 1.79& 6.59& F&1.09& 6.87\\  \hline
\end{tabularx}
\end{table}

\subsection{Flame structure}
\begin{figure}[tb]
    \centering
    \includegraphics[width=0.7\linewidth]{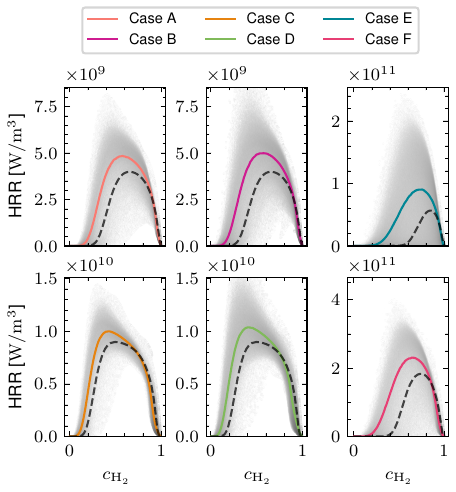}
    \caption{Volumetric heat release rates versus progress variable for various cases in Table \ref{tab:case_params}. Solid lines show conditionally averaged values for turbulent flames; dashed lines show equivalent laminar 1D flames. The shaded area represents scatter points of unconditioned values from DNS data.}
    \label{fig:scatterplot_HRR}
\end{figure}

In the previous section, we highlighted how flame speed and position are influenced by the intensity of turbulence, wrinkling and operating pressure. More quantitative insights on this behaviour are provided next. 
Figure~\ref{fig:scatterplot_HRR} displays the scatter plot of the total volumetric heat release rate for all cases in terms of the hydrogen based progress variable, $c_{\rm H_2}$. The solid line indicates conditional average values and the dashed line represents the 1D counterflow flames (computed using the 1D solver of CANTERA~\citep{cantera}) at the corresponding conditions of strain and pressure. Increasing turbulence intensity in cases A to B and C to D causes the conditional mean to further depart from the laminar curve, which is due to the increased effective tangential strain on the flame. This effect seems even stronger for the high pressure cases (E and F).
Besides, turbulent cases seem to be slightly more skewed to the left than laminar counterpart, which is particularly visible for case D. This implies that in turbulent flames the peak of  heat release rate occurs at a lower values of progress variable than in laminar cases at the same conditions.

At a pressure of \SI{5}{\bar}, the peak heat release rate is approximately an order of magnitude higher than in the corresponding atmospheric-pressure cases at the same turbulent intensity (cases B to E  and D to F). Nevertheless, it is interesting to note that the heat release for low progress variable values (0<$c_{\rm H_2}$<0.2) is lower than the corresponding atmospheric case, while the peak moves toward higher progress variable values. 
This behaviour is consistent with the finding of
\cite{wang2018pressure}, which suggested that the reduced mobility of atomic hydrogen to diffuse from the reaction zone to the preheat zone under high pressure limits the heat release from the pressure-dependent exothermic reaction in Eq.~\eqref{eq:H} at low temperatures or progress variable regions. Also, while differential diffusion can increase heat release in low-temperature zones~\citep{carlsson2015flame},  this influence was observed to decrease for lean premixed flames at higher pressure~\citep{wang2018pressure}.

\begin{figure}[tb]
    \centering
    \includegraphics[width=0.7\linewidth]{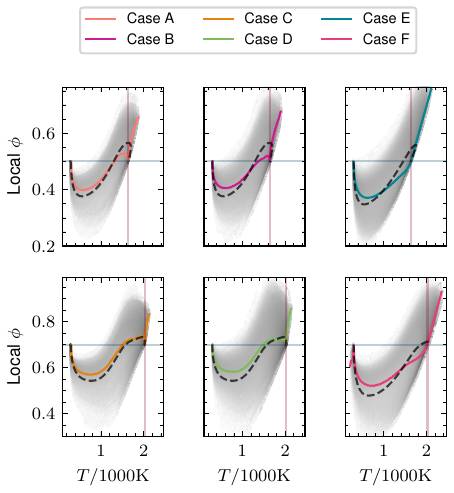}
    \caption{Local equivalence ratio versus temperature for the cases in Table \ref{tab:case_params}. Solid lines show conditionally averaged values for turbulent flames; dashed lines show equivalent laminar 1D flames. The shaded area represents scatter points of unconditioned values of DNS data.}
    \label{fig:scatterplot_local_phi}
\end{figure}

Figure~\ref{fig:scatterplot_local_phi} presents scatter plots of the local equivalence ratio versus the local temperature to assess the influence of turbulence intensity and pressure on differential diffusion in strained flames. The solid line denotes conditional average values, while the dashed line corresponds to 1D flames at equivalent conditions of bulk strain and pressure. For the laminar cases, the local equivalence ratio initially decreases and then re-increases before returning to the nominal value, as one would expect for hydrogen lean strained flames~\citep{Law1989,porcarelli2024mitigation}. 
Turbulent flames are, however, observed to exhibit more extensive super-adiabatic temperature regions as compared to laminar 1D flames, and the local  equivalence ratio is observed not to return to the nominal value, but rather significantly increase towards unity in the region of the highest (super-adiabatic) temperatures. 
Increasing pressure further enhances both the degree of super-adiabaticity, which is attributed to increased flame heat release, and the equivalence ratio variation, suggesting that the coupling between preferential diffusion and tangential strain (which is increased for the high pressure cases as will be shown later) is stronger at these conditions.

Another interesting observation is the following. It is known that in a flat, positively strained, lean premixed hydrogen flame, molecular hydrogen diffuses to the products faster than oxygen~\citep{VanOijenDBTBdG2016}, resulting in a reduction of the Bilger mixture fraction in the preheat zone. As demonstrated by \cite{porcarelli2024mitigation}, this leaning effect is suppressed by positive strain. A comparison between cases (A to B) and (C to D) in Fig.~\ref{fig:scatterplot_local_phi} reveals that, under constant bulk strain, increased turbulence intensity further mitigates preferential diffusion effects. On the contrary, increasing the pressure results in a more marked leaning, which is observed for both laminar and turbulent conditions (see cases B to E and D to F). Although this may seem contradictory, this result is the consequence of the reduced flame thickness at high pressure, leading to stronger gradients of species and thus a stronger leaning. The increase of effective tangential strain on the flame due to the turbulent motion indeed is observed to still reduce the leaning of the flame if one only looks at the high pressure cases E and F.



\begin{figure}[tb]
\centering
\includegraphics[width=0.6\linewidth]{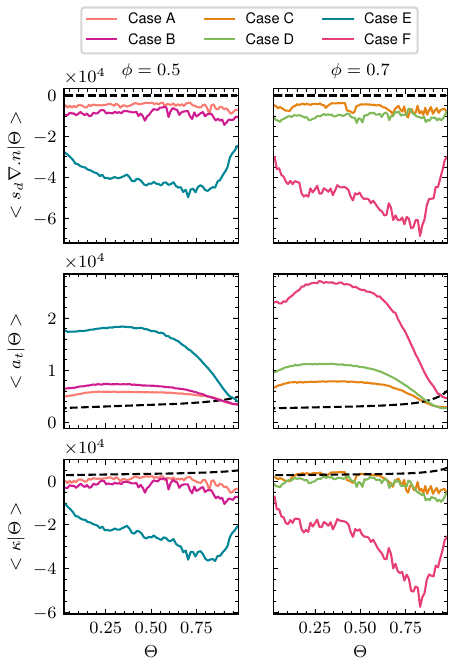}
\caption{Conditional averages of flame curvature rate, tangential strain rate, and stretch rate versus the reduced temperature ($\Theta$) for two equivalence ratios and both atmospheric and high pressure (HP). The unit for these rates is per second. The legend reports values of turbulent intensities.} \label{fig:strainStretch}
\end{figure}

\begin{figure}[tb]
    \centering
    \includegraphics[width=0.6\linewidth]
    {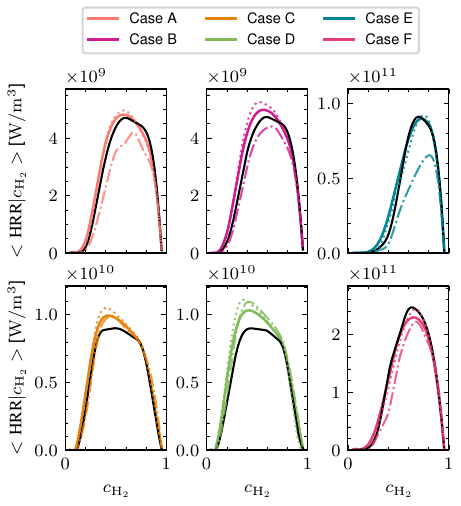}
    \caption{Conditional average of heat release rate ($\textnormal{HRR}$) as a function of the \ce{H2} progress variable. Colors denote different cases (see Table \ref{tab:case_params}). The colored solid lines represent the conditional average over all scatter points (as in Fig.~\ref{fig:scatterplot_HRR}).  The dotted lines correspond to zero-curvature  points, and the dash-dotted lines indicate zero-stretch points. The black solid lines represent the conditional average for points at zero strain rate.}
    \label{fig:conditional_HRR}
\end{figure}

Figure~\ref{fig:strainStretch} illustrates how turbulence affects flame structure and behavior via conditional averages of flame curvature rate, tangential strain rate, and stretch rate against reduced temperature $\Theta \equiv (T-T^u)/(T^b-T^u)$, where superscripts $u$ and $b$ refer to unburnt and adiabatic conditions respectively. Dashed lines in the plots indicate corresponding values from 1D flames at \SI{1}{\bar}, and are shown for reference purposes.
The curvature rate is calculated as $s_d \nabla\cdot \mathbf{n}$ using $\mathbf{n}=-\nabla c / |\nabla c|$ as the flame's normal vector pointing towards the reactants, $c$ as the progress variable based on the mass fraction of \ce{H2O}, and $s_d= (1/|\nabla c|) {Dc}/{Dt}$ as the flame displacement speed. The tangential flame strain rate is given by $a_t= \nabla \cdot \mathbf{u}-n_i S_{ij}n_j$, with $S_{ij}=(\partial u_i/\partial x_j + \partial u_j/\partial x_i)/2 $ as the strain rate tensor element, and flame stretch is the sum of these two terms: $\kappa = a_t + s_d \nabla \cdot n$. 
The numerical results in Fig.~\ref{fig:strainStretch} show similar qualitative trends in the rates of curvature, strain, and stretch for different values of turbulence intensities and pressures for both equivalence ratio conditions. At \SI{1}{\bar}, increasing the TI (cases A to B and C to D)  shifts the curvature rate distributions to become more negative for both equivalence ratios, indicating a greater convex flame area toward the reactants. This trend significantly intensifies at \SI{5}{\bar} due to the higher effective $u'/s^\text{0}_\text{L}$. In fact, while $u'$ is constant for both high and low pressures, $s^\text{0}_\text{L}$ decreases with pressure (see Table~\ref{tab:case_params}), leading to an increase in flame wrinkling.
The tangential flame strain rate is observed to increase with TI and pressure; it stays steady in the preheat zone, and decreases sharply towards the laminar level $({\rm TI}\approx0)$ in the reaction zone. This reduction is partially due to flame-induced turbulence modification, where high-temperature values raise kinematic viscosity, lowering the local value of the turbulent Reynolds number, and causing relaminarization. The laminar counterflow of the product stream also damps any flame-generated turbulence as the reduced temperature approaches unity.
Overall, 
the flame stretch rate ($\kappa$), i.e., the overall rate of change in the flame surface area, becomes more negative with increasing TI, reaching a minimum within the reaction zone. This effect is more vivid at \SI{5}{\bar} due to the increased effectiveness of turbulence. Note that, unlike for laminar conditions, where the overall stretch rate is positive, negative stretching is dominant for turbulent cases. This is due to the fact that turbulence increases negative curvature rates ($s_d \nabla\cdot \mathbf{n}$) more than the positive tangential strain rate in lean premixed hydrogen flames. This results can be seen by the fact that the increase in flame surface area due to turbulent wrinkling on the cold fresh-gas side is limited by  strain in turbulent conditions, but this limiting effect becomes less effective as TI or pressure increase as curvature tends to increase in magnitude more than strain.
This increase in negative curvature is, however, believed to be the results of turbulent eddies being  convected towards the flame in the current setup. Nevertheless, it is important to notice that while the overall stretch decreases with increasing TI, the peak value of conditional HRR in \autoref{fig:conditional_HRR}) increases, suggesting that its behaviour is dominated by tangential strain and not curvature. This is consistent with the observations at increasing bulk strain rate in~\cite{fathi2025}.

The behaviour of flame-tangential strain is further investigated by looking at its flame-surface average evolution in time.
Flame surface statistics are characterized using the generalized flame surface averaging approach based on the flame surface density (FSD), defined as \(\Sigma \equiv |\nabla c|\). The generalized FSD-weighted average of a quantity \(Q\) is calculated as $<Q>_s = {\langle \Sigma Q \rangle}/{\langle \Sigma \rangle}$, where $\langle \cdot \rangle$ denotes the volume average.
\begin{figure}[tb]
\centering
\includegraphics[width=0.6\linewidth]{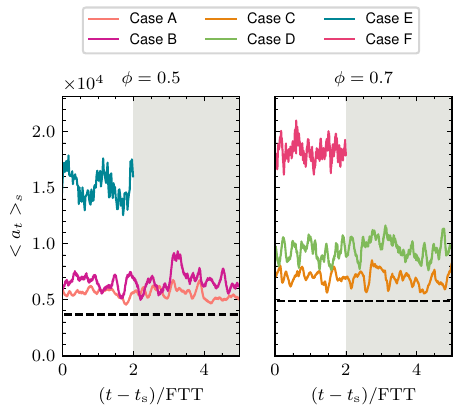}
\caption{Variations in flame-surface density averaged value of tangential flame strain rate. All cases have the same bulk strain rate of \SI{2000}{\per\second} and a starting time for statistics collection, $t_{\mathrm{s}}$, of 5 FTT.}\label{fig:at}
\end{figure}
Figure~\ref{fig:at} shows the changes in the tangential flame strain rate at different turbulence intensities and pressures for the same bulk strain rate of \SI{2000}{\per\second}. The dashed lines refer to the 1D laminar flame at 1 bar. For both equivalence ratios, the results show that increasing turbulence intensity or operating pressure  significantly increases the absolute  tangential strain rate at the flame surface. The observed differences between the two lean cases are due to three primary factors: (1) the change in the location of the stagnation point due to the distinct densities of fresh and burned gas inflows, (2) the inherent variation in laminar flame speeds, and (3) the enhancement induced by turbulence on the flame speed at higher TI levels or operating pressure. Having a larger preheat region for the $\phi=0.5$ case, which weakens the turbulent eddies before reaching the heat-releasing region, leads to less corrugation of the flame front. This corresponds to the two flames being in different combustion regimes as depicted in Fig.~\ref{fig:borghi}. In general, the $\phi=0.7$ flame experiences greater absolute strain effects as compared to its ultra-lean counterpart for the same bulk strain, TI and pressure conditions.

Next, the effect of strain and curvature on the HRR are analysed. Figure~\ref{fig:conditional_HRR} shows the conditional average of the heat release rate as a function of the progress variable based on the fuel mass fraction over all data points. The curves corresponding to subsets of the dataset at zero curvature, zero strain, bulk strain (i.e. all points for which the flame-tangential strain equals the imposed bulk strain of \SI{2000}{1/s}), and zero stretch, are also shown.
Note that points at zero stretch do not imply that both strain and curvature are zero, but that their magnitudes are equal instead. By the analysis of the figure, the following important observations can be made:
\begin{itemize}
    \item For the two cases at 1 bar and 20\% TI (cases A and C),  the zero-strain curve is slightly below the conditional mean, while the zero-curvature one is slightly above. This implies that strain increases the HRR and curvature decreases it (as it is prevalently negative, see Fig.~\ref{fig:strainStretch}). At 40\% TI (cases B and D), the deviation between zero-strain or zero-curvature curves from the conditional mean is larger, implying both strain and curvature effects are stronger, consistently with the fact that their magnitude has increased (also see Fig.~\ref{fig:strainStretch}). 
    \item Figure~\ref{fig:strainStretch} indicates that stretch overall decreases when increasing TI (negative curvature increases in magnitude more than positive strain). However, the corresponding HRR in Fig.~\ref{fig:conditional_HRR} is observed to still increase, implying that the effect of strain is stronger than that of curvature, as was suggested by~\citep{fathi2025}. This is further confirmed by the fact that the curve at zero strain, for both equivalence ratios, only mildly decreases when TI increases from 20\% to 40\% TI, while the zero-stretch and zero-curvature counterparts present a  marked increase. This indicates that it is the turbulence-driven strain that dictates the overall behaviour of the coupling between stretch, differential diffusion and HRR, and not turbulence-driven curvature. 
    \item For all cases at $\phi=0.5$, the zero-stretch curve is observed below the conditional mean, while at $\phi=0.7$ it is either similar or above the conditional mean. Since zero-stretch locally implies $a_T-s_d\nabla \cdot n = 0$ (and not  $a_T = s_d\nabla \cdot n = 0$), and since as observed earlier strain effect on HRR is stronger than curvature, this behaviour simply implies that values for which strain equals curvature are, on average, larger in magnitude at $\phi=0.7$. This is consistent with the fact that both strain and curvature conditional averages increase in magnitude with equivalence ratio (see Fig.~\ref{fig:strainStretch}).
    \item At higher pressure (cases E and F), the relative increase of (negative) curvature as compared to the corresponding cases at 1 bar is much stronger than the increase of strain. Consequently the overall stretch level is significantly more negative at higher pressure despite strain increases (again see Fig.~\ref{fig:strainStretch}). As a consequence, the curves at zero strain and zero curvature are much closer to the conditional mean as compared to the corresponding case at 1 bar and 40\% TI. By inspection of the values of conditional curvature and strain in Fig.~\ref{fig:strainStretch}, this suggests that overall effects of strain and curvature become comparable when curvature is about twice in magnitude than strain.
\end{itemize}

The above analysis indicates that turbulence-induced strain has an overall stronger impact on the flame heat release than strain-induced curvature. Nevertheless, the effect of curvature remains critical for the production of flame surface, which in turns affects NO$_x$, as will be discussed next.

\subsection{NOx emissions}\label{sec:NOx}
\ce{NOx} production occurs both within the thin reaction zone (in-flame \ce{NOx}) and downstream in the postflame region. This can be observed by looking at Fig.~\ref{fig:3d_rendering}, where the blue iso-surfaces in the figure representing the Mach number and the red iso-surfaces representing the net \ce{NO} generation rate, highlight spatial zones of significant turbulence and \ce{NOx} production. 
This section explores (i) how TI and pressure individually affect in-flame and postflame \ce{NOx} production; and (ii) the impact of pressure and flame-turbulence interactions on the \ce{NOx} stretch index in highly strained hydrogen flames.

\subsubsection{In-flame and postflame NOx}
\begin{figure}[tb]
\centering
\includegraphics[width=0.5\linewidth]{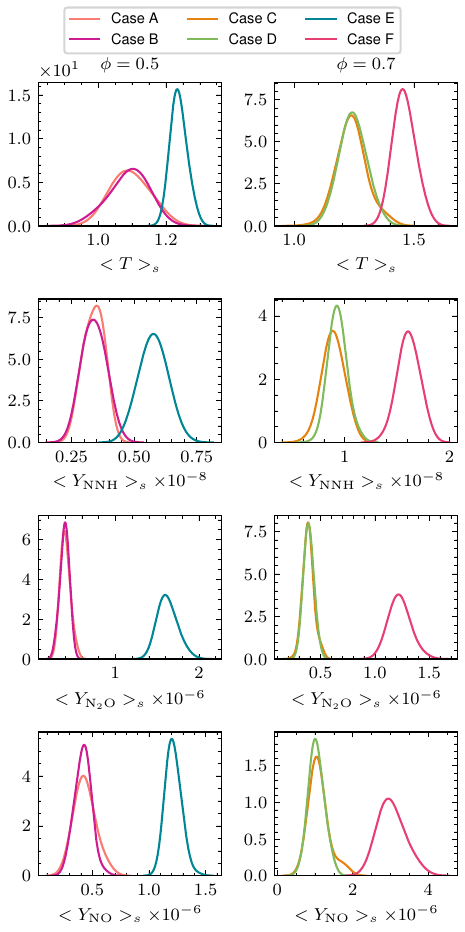}
\caption{Probability density function of the FSD-averaged temperature along with \ce{NO}, \ce{N2O} and \ce{NNH} mass fractions.} \label{fig:KDE_flameNOx}
\end{figure}

Figure~\ref{fig:KDE_flameNOx} presents kernel density estimation (KDE) plots for the probability density function of the FSD-averaged temperature and mass fractions of NNH, \ce{N_2O} and NO. The figure suggests that the primary formation pathways for the in-flame \ce{NOx} including the Zeldovich, \ce{NNH} and \ce{N2O} routes exhibit minimal sensitivity to increased TI (from $0.2$ to $0.4$) relative to pressure effects. In particular, both the modal values and the probability distributions of the key intermediate species shown remain roughly unchanged. This insensitivity arises because the turbulent Reynolds number based on the integral scales in our cases is less than 2800, and hence the flow remains within the moderate turbulent regime according to \cite{driscoll2020}, where turbulent eddies cannot substantially perturb reaction zones governed by the same bulk strain rate. 
A further inspection of the KDE plots reveals that increasing TI reduces the occurrences of high values of the \ce{NO} and \ce{N2O} mass fractions (the effect on the former being stronger), which is attributed to the higher absolute tangential strain rates at the higher TI.
The opposing trend is observed for the \ce{NNH} mass fraction. These observations are also consistent with the findings of \cite{fathi2025effects}.

The significant differences observed for the cases at high pressure in Fig.~\ref{fig:KDE_flameNOx} cannot be justified by the sole effect of turbulence and strain. 
Increasing the operating pressure from 1 to \SI{5}{\bar} in fact fundamentally restructures the formation chemistry of \ce{NOx}, and distinct sensitivities to the NOx formation pathways are observed for the two equivalence ratio cases. In particular, at \SI{5}{\bar}, \ce{NOx} is observed to significantly increase across all major pathways, in particular:
\begin{itemize}
\item The \ce{NNH} pathway shows an increase in NNH species mass fraction of about 2 and 1.5 times as compared to the cases at lower pressure;

\item The \ce{N2O} route shows a rise of about 4 times at ultra-lean versus about 3 times at lean conditions;

\item  Thermal \ce{NOx} becomes increasingly dominant at higher pressures due to elevated flame temperatures. In particular, an increase of about \SI{150}{K} in the mode value is observed at $\phi=0.5$ versus about \SI{200}{K} at $\phi=0.7$. This increase is a consequence of stronger super-adiabsatic temperature in the flame, which will be discussed later.
\end{itemize}

In general, while the ultra-lean condition ($\phi=0.5$) exhibits a higher relative \ce{N2O} enhancement, the lean flame ($\phi=0.7$) experiences stronger thermal \ce{NOx} production. Consequently, the net in-flame \ce{NO} production increases by a factor of 2.5 and 3 for $\phi=0.5$ and $\phi=0.7$, respectively, by increasing the operating pressure 5 times. This higher increase in the generation of \ce{NO} for $\phi=0.7$ arises from thermal pathway compensation—its higher baseline temperature increases the pressure-driven thermal kinetics more effectively than the \ce{N2O} pathway.
These results highlight pressure's kinetic influence on \ce{NOx} chemistry, with three-body recombination (\ce{N2O}) and temperature-responsive pathways displaying different responses to pressure rise.

\begin{figure}[tb]
\centering
\includegraphics[width=0.5\linewidth]{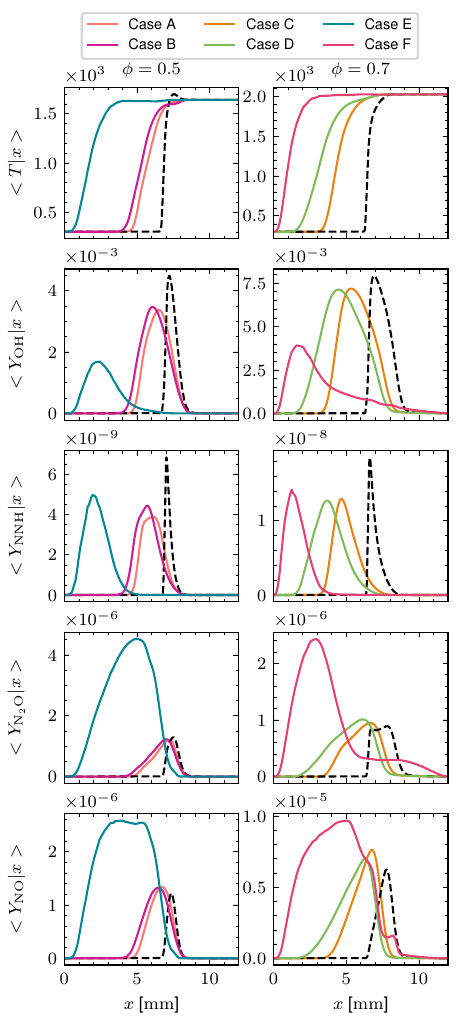}
\caption{Conditional average profiles of temperature and species mass fractions along the axial direction at different turbulence intensities and pressures.
The dashed line represents laminar flame conditions at \SI{1}{\bar}.}\label{fig:NOprofiles}
\end{figure}

Time-averaged profiles of temperature, \ce{OH} and \ce{NOx}-related species,  shown in Fig.~\ref{fig:NOprofiles}, offer further insight into the relation between  reaction zone and \ce{NOx} formation dynamics under varying turbulence and pressure conditions. The peak \ce{OH}, which marks the location of the flame, moves towards the turbulent inflow boundary with increasing turbulence and pressure, which is consistent with the flame locations reported in Table~\ref{tab:stags}. The thickness of the reaction zone, determined from the \ce{OH} profile full-width-at-half-maximum (FWHM), remains mostly unchanged as the TI increases. This width  is approximately 2.5 and 2 times higher than the reaction zone thickness of that for the laminar low-pressure case, respectively for $\phi=$ 0.5 and 0.7.
The  mean temperature profiles, also shown in Fig.~\ref{fig:NOprofiles}, demonstrate the thickening of the flame brush with increasing TI at \SI{1}{\bar}. At \SI{5}{\bar} with TI of 0.4, this broadening is reduced as one would expect due to the significantly smaller laminar thermal thickness; see Table~\ref{tab:case_params}. 

At high pressure, the maximum \ce{NNH} and \ce{N2O} mass fractions increase {three to four times}, mirroring FSD-averaged trends. In the laminar burnt gas stream, a small amount of \ce{N2O} is also formed from the dissociation of \ce{H2O} with the excess \ce{O2}.
Quantitative integration of \ce{NO} mass fraction profiles reveals distinct scaling behaviors under turbulent and pressurized conditions. At low pressure (\SI{1}{\bar}), increasing TI from 0 (dashed lines) to 0.4 enhances the total \ce{NO} production 2.5 times for $\phi=0.5$ and 2 times for $\phi=0.7$. This increase comes from the broadening of the flame surface area; see the area ratios in Table.~\ref{tab:Ino}.
%
Moreover, increasing operating pressure to \SI{5}{\bar} drives substantially larger enhancements in generation of \ce{NOx}: total \ce{NO} increases approximately 4.5 times for $\phi=0.5$ and 2.5 times for $\phi=0.7$ relative to their counterparts at \SI{1}{\bar}. Also, the ultra-lean condition exhibits a stronger sensitivity to the \ce{N2O}-intermediate route due to its significant contribution to the total \ce{NOx} generation in the lower temperature environment, while the lean premixed flame experiences thermal \ce{NOx} dominance due to elevated temperatures. Note that despite the lower relative enhancement at $\phi=0.7$, the absolute value of \ce{NO} production remains higher than at $\phi=0.5$ due to higher thermal contribution, confirming the dual dominance of pressure-amplified kinetics and the equivalence ratio on the net emissions.

\begin{figure}[tb]
    \centering
    \includegraphics[width=0.5\linewidth]{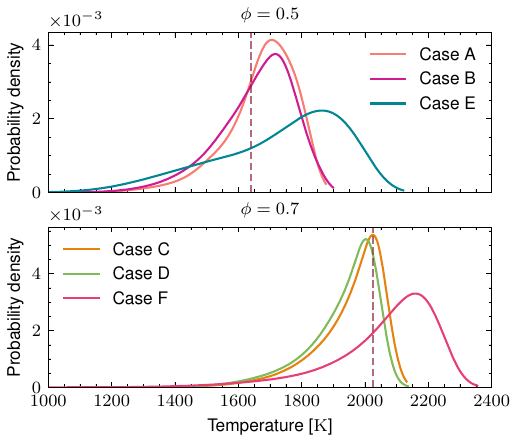}
    \caption{Temperature distribution in the postflame region for
different cases at two equivalence ratios. The dash line shows the equilibrium temperature at 1 bar.}     \label{fig:postflame_pdf_t}
\end{figure}

It is worth noting that, although time-averaged temperature profiles for the turbulent cases exhibit characteristics typical of unitary Lewis number flames without apparent superadiabaticity, probability density functions (PDFs) of instantaneous temperatures (Fig.~\ref{fig:postflame_pdf_t}) reveal significant transient excursions. To mark the post-flame region, statistics are collected for $0.95 < c_{\ce{H2}} < 0.99$. Across all turbulent cases, finite probabilities of superadiabatic temperatures exist in the postflame region, demonstrating turbulence-driven departure from mean behavior. At \SI{1}{\bar}, increasing TI from 0.2 to 0.4 decreases the probability of superadiabatic temperatures due to intensified vortex penetration that entrains cooler fluid into hot products. 
The results also show that equivalence ratio  governs modal behavior. For the \SI{1}{\bar} case, at $\phi=0.5$, the mode  is around \SI{1700}{K} ($\sim$\SI{50}{K} superadiabatic), while at $\phi=0.7$, it persists at around \SI{2000}{K} ($\sim$\SI{50}{K} subadiabatic). Increasing pressure to \SI{5}{\bar} affects significantly the PDF. At $\phi=0.5$ the mode of the distribution rises to \SI{1850}{K} and at $\phi=0.7$ it increases to \SI{2170}{K}. These values are significantly above the increase of equilibrium temperature due to Le Chatelier's principle, and are explained by larger superadiabatic temperatures.
This  transition to sustained superadiabatic modes at high pressure is hidden in temporal mean profiles by turbulent flame thickening, but it can critically enhance postflame thermal production of \ce{NOx}. The increase in modal temperature exponentially accelerates the Zeldovich-mechanism rates, directly contributing to the elevated \ce{NO} observed in spatially averaged profiles. 

\subsubsection{NOx stretch index}
To quantify the impact of turbulence intensity and pressure on \ce{NOx} generation as compared to unstretched conditions, the \ce{NO} production stretch factor is calculated following the methodology of \cite{driscoll2020}:
%
${P}/{P_0} = ({A}/{A_0}) I_{\ce{NO}}, $
%
where $P = \iiint \dot{\omega}_\text{NO} \, dV $ represents the net \ce{NO} production rate in the computational volume, $P_0 = A_{yz}\int \dot{\omega}_\text{NO} \text{d}x$ is the generation of zero-stretched \ce{NO} calculated utilizing the {CANTERA} free flame module.  The time-averaged values of the \ce{NO} production rate ratio ($P/P_0$), flame surface ratio ($A/A_0$), and \ce{NO} index ($I_{\ce{NO}}$) are summarized in Table~\ref{tab:Ino}.
As expected, the turbulent flame surface increases with higher TI and pressure for both equivalence ratios. The net \ce{NO} production rate shows similar patterns. For both equivalence ratio conditions, the increase in TI expands the flame surface and enlarges the active zone where \ce{NOx} can be generated, as illustrated in Fig.~\ref{fig:snaps_fsd}, boosting the generation of \ce{NOx} in the counterflow setup. Increasing the operating pressure increases the mode of the postflame temperature in addition to broadening the distance between the stagnation point and the location of the flame (see Table.~\ref{tab:stags}) where NOx can be generated in the present setup. For high-pressure cases, in addition to acceleration due to higher temperature, the \ce{N2O} intermediate root becomes more active due to higher third-body concentrations in \ce{NOx} production. The latter is more important for ultra lean cases.

\begin{table}
\centering
\fontsize{8pt}{9pt}\selectfont
\caption{Averages of the flame surface ratio, \ce{NO} production rate ratio, and \ce{NO} stretch factor. Turbulent values given as temporal mean $\pm$ standard deviation.}\label{tab:Ino}

\begin{tabularx}{\linewidth}{|Y|Y|Y|Y|}
\hline
\multicolumn{4}{|c|}{ \( \phi=0.5 \) }   \\ \hline 
& \( A/A_0 \) & \( P/P_0 \) & \( I_{\ce{NO}} \) \\ \hline
Case A& $2.01 \pm 0.32$ &  $3.94 \pm 0.77$ & $1.96 \pm 0.26$\\ \hline
Case B& $2.44\pm0.53$ &$4.47 \pm 1.18$& $1.83 \pm 0.28$ \\ \hline
Case E& $8.83 \pm 0.85$ & $34.5 \pm 4.62$& $3.87 \pm 0.26$\\  \hline
\end{tabularx}

\begin{tabularx}{\linewidth}{|Y|Y|Y|Y|}
\hline
\multicolumn{4}{|c|}{ \( \phi=0.7 \) }   \\ \hline 
& \( A/A_0 \) & \( P/P_0 \) & \( I_{\ce{NO}} \) \\ \hline
Case C&  $2.01 \pm 0.35$ & $0.64 \pm 0.09$ &$0.32 \pm 0.04$ \\ \hline
Case D& $2.73 \pm 0.47$ & $0.78 \pm 0.10$ &$0.29 \pm 0.03$\\ \hline
Case F& $5.86 \pm 0.61$ & $2.45 \pm 0.26$ &  $0.42 \pm 0.04$\\  \hline
\end{tabularx}

\end{table}

The \ce{NO} stretch factor (\( I_{\ce{NO}} \)) provides further insight. For $\phi = 0.5$, $I_{\ce{NO}}$ exceeds 1 while $I_{\ce{NO}}$ remains below 1 for $\phi = 0.7$. 
Moreover, for low-pressure cases $I_{\ce{NO}}$ decreases with increasing TI. This shows that the additional induced flame tangential strain rate as shown in Fig.~\ref{fig:at}, which results from the increased TI, leads to a reduction in the NOx production rate per unit flame area, which demonstrates that the turbulence-driven mean (positive) tangential strain acts similarly to the bulk strain in the suppression of \ce{NOx}.
At high pressure, the turbulence-driven mean tangential strain is higher than at low pressure. Nevertheless, increasing pressure increases the \ce{NO} stretch factor by approximately 2 and 1.5 for equivalence ratios of 0.5 and 0.7, respectively. This increase happens despite the limiting effect on \ce{NOx} of the increased strain and is mainly due to pressure that amplifies all reaction rates through a temperature increase and three-body formation kinetics of \ce{N2O}, while moderate turbulence primarily perturbs transport, not elementary reactions, within this strain regime. In order to shed more light on the latter point, laminar NO production rates for the two equivalence ratios and pressures investigated in the present work are further reported in Table~\ref{tab:Ino_cantera}, along with the corresponding stretch factor. By analysing the data in the table and comparing with those for the turbulent flames, the following observations can be made:
%
%


\begin{table}
\centering
\fontsize{8pt}{9pt}\selectfont
\caption{Comparison of \ce{NO} production rates in laminar free and counterflow flames, and the corresponding \ce{NO} stretch factor, for different equivalence ratios and pressure.}\label{tab:Ino_cantera}

\begin{tabularx}{\linewidth}{|Y|Y|Y|Y|}
\hline
\( (\phi,p)\)& \( P_0 \)  & \( P  \) & \( I_{\ce{NO}} \) \\ \hline
$(0.5, \SI{1}{bar})$& \SI{5.82e-07}{} &  \SI{8.93e-07}{} & 1.533\\ \hline
$(0.5, \SI{5}{bar})$& \SI{1.83e-06}{} &  \SI{3.97e-06}{} & 2.163\\ \hline 
$(0.7, \SI{1}{bar})$&  \SI{2.04e-05}{} &  \SI{6.61e-06}{} & 0.324 \\ \hline
$(0.7, \SI{5}{bar})$& \SI{9.63e-05}{} &  \SI{3.18e-05}{}& 0.331 \\ \hline 
\end{tabularx}

\end{table}

\begin{enumerate}
    \item Increasing tangential strain rate on the flame always reduces NOx production per unit of flame area, under fixed operating conditions, regardless of whether this increase is via the imposed bulk strain or the effect of turbulent motion; 
    \item The peak (conditional) superadiabatic temperature and peak HRR increase with increasing TI (due to the effect of strain on flames at $\rm{Le}<1$ \citep{Law1989}, see Figs.~\ref{fig:scatterplot_HRR} and \ref{fig:scatterplot_local_phi}), despite higher TI also implies better mixing with the cold reactants. Nevertheless, for a fixed pressure condition, the effect of \ce{NOx} suppression by strain is stronger than increase of \ce{NOx} due to the strain-driven superadiabatic temperatures;
    
    \item At the regimes investigated in this study, the increase of flame surface area due to the increase of TI is larger than the decrease of $I_{\rm NO}$, so NO increases with TI overall and the increased tangential strain only limits this increase;
    \item For the laminar unstretched cases, the overall increase of NO production with pressure is due to chemistry and temperature increase (due to the stronger HRR and only mildly by an increase in equilibrium temperature); to these factors one has to add the occurrence of superadiabatic temperatures for the stretched laminar cases (which do not occur in unstretched cases). By comparing the relative increase of NO in unstretched ($P_0$) and stretched ($P$) conditions, one finds that the contribution to NO due to superadiabatic temperature is about 40\% at $\phi=0.5$ (about 60K more) and 2\% at $\phi=0.7$, which is equivalent to looking at the relative increase of $I_{\rm NO}$. 
    This is because at $\phi=0.7$, superadiabatic temperatures are very mild due to the positive Ma, consistently with the mean temperature values for turbulent cases observed for Figs.\ref{fig:scatterplot_local_phi} and \ref{fig:NOprofiles};
    \item By calculating the same relative increase of $I_{\rm NO}$ for the turbulent cases, one finds that the contribution of superadiabatic temperatures on \ce{NOx} production gives an extra $210\%$ and $140\%$ increase respectively for $\phi=0.5$ and $\phi=0.7$. This increase already takes into account the limiting effect of the additional tangential strain (due to the increased pressure) on NOx production, implying
    that the additional strain, unlike for the cases at same pressure and higher TI, is not able to compensate the thermal-NO effect due to the strong superadiabatic temperatures observed for the pressurized cases (see Fig.~\ref{fig:scatterplot_local_phi});
    \item Since the tangential strain experienced by the flame at turbulent conditions is higher than in the corresponding laminar case at identical operating conditions, the observed additional super-adiabaticity must be due to  curvature, which thus contributes to \ce{NOx} production by both increasing local temperatures and flame surface.
    
\end{enumerate}

%% file: FTaC_inputs/05_Conclusions.tex
\section{Conclusions}
\label{sec:conclusion}
The effects of turbulence intensity and operating pressure on flame structure and NOx have been studied in this work
for lean premixed hydrogen flames under high bulk strain rate conditions. 
Direct numerical simulations (DNS) have been performed for this purpose for two equivalence ratios $\phi=0.5$ and 0.7, corresponding to negative and mildly positive Markstein lengths, and  two operating pressures of 1 bar and 5 bar, using a counterflow, reactants-to-products setup  with imposed bulk strain rate of 2000 ${\rm s}^{-1}$.

It is observed that turbulence affects flame topology by enhancing the negative curvature rate and the positive flame tangential strain rate, as well as by increasing  the flame surface area; and pressure is observed to amplify these effects. In terms of flame response to stretch, results indicate that turbulence-induced strain is about twice as effective that curvature in affecting the heat release rate. Strain and curvature effects become however comparable at 5 bar due  to a stronger relative increase of curvature with pressure. In terms of emissions,
results indicate that while turbulence has minimal effect on in-flame \ce{NOx}, it affects overall \ce{NOx} generation in two ways: (i) increased flame area leads to more \ce{NOx}, and (ii) increased mean strain leads to less \ce{NOx}. While the present work demonstrates that \ce{NOx} production per unit of flame area is always suppressed by NOx,
the effect of flame area increase due to increased turbulent intensity (for the same level of imposed bulk strain) is observed to be stronger. Moreover, a pressure increase  is observed to significantly alter reaction kinetics by (i) increasing \ce{N2O} intermediate \ce{NOx} through recombination of three bodies;  (ii) increasing heat release rate and thermal NOx due to the increase in the temperature; and (iii) shifting (superadiabatic) temperature modes (about 100 \unit{K}) in postflame regions.

An analysis on the NO stretch factor indicates that 
for both equivalence ratio conditions, turbulence suppresses per-area production rate of \ce{NO} by inducing an additional tangential flame strain. Nevertheless, while higher pressure also is observed to imply higher tangential strain rate on the flame, the production per flame area still increases at high pressure conditions due to an increase on NOx formation across all routes and in particular the occurrence of strong super-adiabatic temperatures, which are strongly enhanced by curvature at turbulent conditions.